\documentclass[conference]{IEEEtran}

\usepackage{amsmath,amssymb,amsfonts,amsthm,mathtools}
\usepackage[utf8]{inputenc}
\usepackage[T1]{fontenc}
\usepackage[hidelinks]{hyperref}
\usepackage{url}
\usepackage{booktabs}
\usepackage{array}
\usepackage{microtype}
\usepackage{xcolor}
\usepackage{graphicx}
\usepackage{tikz}
\usetikzlibrary{arrows.meta}
\usepackage{subcaption}
\usepackage{algorithm}
\usepackage{algorithmic}
\usepackage{cite}
\usepackage{placeins}

\usepackage[capitalize,noabbrev]{cleveref}

\makeatletter
\renewcommand{\section}{\@startsection{section}{1}{\z@}%
  {1\baselineskip plus .2\baselineskip minus .1\baselineskip}%
  {.5\baselineskip plus .1\baselineskip minus .1\baselineskip}%
  {\normalfont\normalsize\centering\scshape}}
\renewcommand{\subsection}{\@startsection{subsection}{2}{\z@}%
  {.75\baselineskip plus .15\baselineskip minus .1\baselineskip}%
  {.35\baselineskip plus .1\baselineskip minus .05\baselineskip}%
  {\normalfont\normalsize\itshape}}
\renewcommand{\subsubsection}{\@startsection{subsubsection}{3}{\parindent}%
  {.5\baselineskip plus .1\baselineskip minus .05\baselineskip}%
  {0ex}{\normalfont\normalsize\itshape}}
\renewcommand{\paragraph}{\@startsection{paragraph}{4}{2\parindent}%
  {.25\baselineskip plus .05\baselineskip minus .05\baselineskip}%
  {0ex}{\normalfont\normalsize\itshape}}
\makeatother

\theoremstyle{plain}
\newtheorem{theorem}{Theorem}
\newtheorem{proposition}{Proposition}

\theoremstyle{definition}
\newtheorem{definition}{Definition}
\newtheorem{assumption}{Assumption}
\theoremstyle{remark}

\crefname{assumption}{Assumption}{Assumptions}
\Crefname{assumption}{Assumption}{Assumptions}
\crefname{definition}{Definition}{Definitions}
\Crefname{definition}{Definition}{Definitions}
\crefname{lemma}{Lemma}{Lemmas}
\crefname{figure}{Fig.}{Figs.}
\Crefname{figure}{Fig.}{Figs.}
\Crefname{lemma}{Lemma}{Lemmas}
\crefname{proposition}{Proposition}{Propositions}
\Crefname{proposition}{Proposition}{Propositions}
\crefname{theorem}{Theorem}{Theorems}
\Crefname{theorem}{Theorem}{Theorems}
\crefname{remark}{Remark}{Remarks}
\Crefname{remark}{Remark}{Remarks}
\crefname{appendix}{Appendix}{Appendices}
\Crefname{appendix}{Appendix}{Appendices}

\DeclareMathOperator*{\argmin}{arg\,min}

\newcommand{\ALG}{P_{\mathrm{on}}}
\newcommand{\ALGsub}[1]{P_{\mathrm{on},#1}}
\newcommand{\OPT}{\mathrm{OPT}}
\newcommand{\OPTlp}{\mathrm{OPT}_{\mathrm{LP}}}
\newcommand{\OPTscen}{\mathrm{OPT}_{\mathrm{S}}}
\newcommand{\OPToff}{\mathrm{OPT}_{\mathrm{off}}}
\newcommand{\Ecal}{\mathcal{E}}
\newcommand{\Vcomp}{V_{\mathrm{c}}}
\newcommand{\Qd}{Q_d}
\newcommand{\cd}{c_d}
\newcommand{\csd}{c_d^{\mathrm{S}}}
\newcommand{\load}{\mathrm{load}}
\newcommand{\Deltabar}{\overline{\Delta}}
\newcommand{\half}{\tfrac{1}{2}}
\newcommand{\third}{\tfrac{1}{3}}
\newcommand{\Wt}{\widetilde{W}}

\newif\ifappendix
\appendixfalse

\newcommand{\Cmatch}{C^{\mathrm{match}}}

\appendixfalse

\title{Online Protected In-Network Service Routing with Dedicated and Shared Backup}

\author{\IEEEauthorblockN{Yuxuan Li\textsuperscript{1}, Qinen Song\textsuperscript{2}, Jiaxian Tu\textsuperscript{1}, Lifan Mei\textsuperscript{1,*}}\IEEEauthorblockA{\textsuperscript{1}Academy of Artificial Intelligence and Advanced Technology\\\textsuperscript{2}School of Mathematics and Physics\\Xi'an Jiaotong-Liverpool University, Suzhou, China\\\textsuperscript{*}Corresponding author: Lifan Mei (lifan.mei@xjtlu.edu.cn)}}

\begin{document}

\maketitle

\begin{abstract}
In-network services consume both communication and computing resources, and failure protection intensifies competition for capacity between current and future demands. We study Online Protected Service Routing (OPSR), which jointly makes admission decisions and selects computing nodes and protected routes to maximize accepted value without knowledge of future arrivals. We develop two online resource-pricing algorithms: Tight-Dual OPSR reserves capacity for both primary and backup paths, while RiskGuard-$\eta$ assigns routes to mutually exclusive failure scenarios and allows backup capacity to be shared. Both algorithms update resource prices as reservations accumulate, select the lowest-cost protected configuration, and admit a demand only when its value exceeds this cost. Against the corresponding offline linear-programming (LP) optima at the original capacities and over the same finite candidate sets, Tight-Dual OPSR achieves a tight one-half competitive ratio and RiskGuard-$\eta$ achieves $1/(1+\eta)$. Both guarantees are accompanied by explicit capacity-augmentation bounds for each resource and time slot. Strict variants enforce the original capacities when augmentation is not permitted. Experiments on the G\'EANT topology show that Tight-Dual OPSR and RiskGuard with $\eta=1$ improve accepted value by $3.6\%$--$10.3\%$ over their greedy baselines under matched capacity budgets. For the same admitted demands and scenario routes, shared protection reduces reserved capacity by $8.7\%$--$10.3\%$ relative to dedicated reservation. A $22$-container network emulation verifies dual-path forwarding and notification-triggered switching to precomputed backup routes in a real network stack.

\end{abstract}


\section{Introduction}
\label{sec:intro}

Services such as traffic inspection and edge transcoding consume computing resources at computing nodes and bandwidth along their routes. Large language model inference likewise relies on communication and computing resources~\cite{zhong2024distserve}. As demands arrive and depart, they change the capacity available to other services. An \emph{online} operator must decide which demands to admit, where to process them, and how to route them to maximize accepted value without knowing future arrivals.

Failure protection makes these decisions more demanding. Dedicated $1{+}1$ protection reserves both primary and backup routes, while shared protection allows backup capacity to be reused across mutually exclusive failure scenarios. Selecting a primary path therefore requires a compatible backup and sufficient capacity at both computing nodes. Even a short protected pair can occupy resources needed by later demands. Under shared protection, two backups may reuse capacity when activated in different scenarios, but their loads must be added when the same failure activates both. The additional shared capacity needed to admit a demand thus depends on both its routes and the demands already admitted. The challenge is to coordinate protection and admission while balancing current value against the capacity available for future demands.

Previous online methods provide guarantees for joint routing and processing on unprotected routes~\cite{rinp2024}, or for primary and backup function placement under computing-capacity constraints~\cite{li2020reliability}. We study online admission over complete protected configurations, accounting for both link and computing capacities in every active slot. We call this problem \emph{Online Protected Service Routing} (OPSR), and consider dedicated and scenario-shared protection over supplied, latency-feasible candidate configurations.

\begin{figure}[t]
  \centering
  \includegraphics[width=0.94\columnwidth]{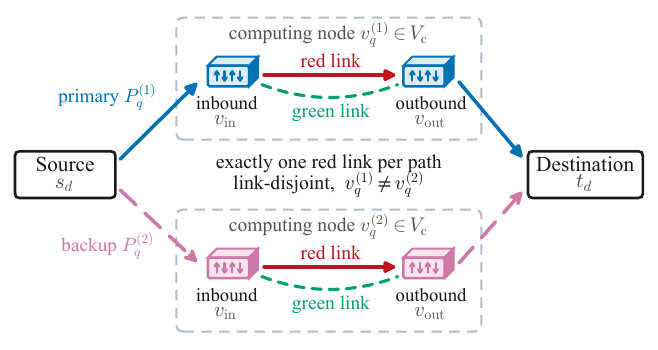}
  \caption{Protected pair $q$ for demand $d$: red links process and green links forward.}
  \label{fig:hero}
\end{figure}

We apply online primal-dual resource pricing~\cite{buchbinder2009} to evaluate each complete protected configuration, jointly selecting its routes and computing nodes. Prices rise as reservations accumulate, making configurations that use heavily reserved resources more costly. This provides a way to weigh the current demand's value against its resource use without predicting future arrivals. Tight-Dual OPSR (TD) prices both routes of a dedicated protected pair (\Cref{fig:hero}); RiskGuard-$\eta$ maintains separate prices for each scenario's capacity constraints while allowing physical backup capacity to be shared. These two algorithms select the lowest-cost candidate and admit the demand only if its value exceeds that cost. Their strict variants instead admit whenever a capacity-feasible candidate exists, using prices to choose among feasible configurations.

The main contributions are as follows. The offline linear-programming (LP) references use the original capacities and the same candidate sets.
\begin{enumerate}
\item For dedicated protection, Tight-Dual OPSR achieves a tight one-half competitive ratio, together with a logarithmic capacity-augmentation bound for each resource and time slot.
\item For scenario-shared protection, RiskGuard-$\eta$ achieves a $1/(1+\eta)$ competitive ratio with an explicit per-scenario capacity bound. Strict variants enforce the original capacities; Strict-RiskGuard also retains a value guarantee under a small-demand condition.
\item Experiments on the G\'EANT backbone show that the strict variants admit more value than greedy baselines at the original capacity. With admitted demands and routes held fixed, sharing reduces reservation relative to dedicated protection. A $22$-container emulation verifies route execution and notification-triggered switching to precomputed backup routes.
\end{enumerate}

\Cref{sec:related} reviews related work; \Cref{sec:model} formulates the problem; \Cref{sec:algoguar} presents the algorithms and guarantees; \Cref{sec:eval} evaluates them; and \Cref{sec:conc} concludes.

\section{Related Work}
\label{sec:related}

Prior work on edge multimedia delivery considers bandwidth prediction and routing optimization~\cite{mei2022thesis}. Joint routing and processing has been studied through multi-commodity flow models with in-network computation~\cite{charikar2018} and online admission algorithms under link and computing capacity constraints~\cite{rinp2024}. DeeP-TE~\cite{yin2026deepte} addresses dynamic traffic engineering, adapting routes from historical routing and link-rate measurements to reduce congestion while limiting routing changes. Reliability-aware service-chain mapping~\cite{fan2017} and online placement methods further consider protected chains~\cite{askari2021protection}, dedicated and shared backups~\cite{masoumi2022dynamic}, multiple virtual network function (VNF) protection modes~\cite{tian2023online}, and software and hardware failures~\cite{zhai2021backup}.

Within this literature, theoretical guarantees address different objectives and resource models. Li \emph{et al.}~\cite{li2020reliability} give online revenue guarantees with bounded computing-capacity violation for primary and backup VNF placement. Their capacity constraints cover computing resources rather than the joint link and computing capacities required by protected routes. Zeng \emph{et al.}~\cite{zeng2025hybrid} and Zheng and Cao~\cite{zheng2025provably} bound the resource cost of individual admitted demands, while Chen \emph{et al.}~\cite{chen2026probabilistic} study offline deployment and allocation of shareable backups. OPSR instead evaluates the total value admitted over an unknown arrival sequence, with dedicated protected pairs or scenario-specific routes constrained by link and computing capacity in every active slot.

For online admission, throughput-competitive routing dates to Awerbuch \emph{et al.}~\cite{awerbuch1993}. Buchbinder and Naor~\cite{buchbinder2009} develop a general primal-dual framework for online packing and covering. Related primal-dual techniques have also been studied in online virtual network embedding~\cite{Even2013GVOP} and segment routing~\cite{Zhang2021QSR}. In OPSR, each admission decision involves a complete protected configuration, requiring joint consideration of communication and computing resources across active time slots and, under shared protection, across different failure scenarios. Compared with the admissible-candidate selection and full-value assignment to the demand dual variable in~\cite{rinp2024}, Tight-Dual OPSR uses exact minimum-cost selection and assigns that variable the residual value.

For failure protection, dedicated $1{+}1$ protection reserves resources for both primary and backup routes~\cite{vasseur2004}, and programmable data planes can implement this protection mechanism~\cite{lindner2020p4}. Classical minimum-total-cost disjoint-path algorithms include Suurballe~\cite{suurballe1974} and Suurballe--Tarjan~\cite{suurballetarjan1984}. Shared backup reduces reservation by accounting for mutually exclusive failure scenarios; shared-risk link groups (SRLGs) can represent correlated link failures~\cite{vasseur2004}. Dedicated and shared protection have also been investigated for offline resource optimization in service function chaining~\cite{Tomassilli2018Reliable}. Protected service-chain provisioning also considers disjoint routes through multiple processing functions~\cite{disjointchain2025}, whereas each OPSR route uses a single computing node.

Latency constraints introduce an additional difficulty in generating protected pairs. The constrained shortest-route problem~\cite{joksch1966,handler1980dual} is a special case of the pair-generation problem considered in \Cref{sec:candidate-hardness}. We therefore distinguish online selection over supplied, latency-feasible candidates from generating those candidates.

\section{System Model and Problem Formulation}
\label{sec:model}

\subsection{Network and Demand Model}

\paragraph{Network}
The physical network is an undirected graph $G_0=(V_0,E_0)$, where $V_0$ is the node set and $E_0$ is the physical-link set. A route can traverse a physical link $e\in E_0$ in either direction, and both directions share one bandwidth capacity $C_e$ per slot $t$ of a finite slot set $T$. The nodes in a subset $\Vcomp\subseteq V_0$ host computing resources: node $v\in\Vcomp$ has computing capacity $N_v$ per slot.

We represent communication and computing capacities in a unified resource model using a split-node construction~\cite{rinp2024}, shown in \Cref{fig:hero}. Each computing node $v\in\Vcomp$ is replaced by an inbound copy $v_{\mathrm{in}}$ and an outbound copy $v_{\mathrm{out}}$, joined by two parallel virtual links. Physical links incident to $v$ attach to $v_{\mathrm{in}}$ on the way in and to $v_{\mathrm{out}}$ on the way out. The \emph{red} link $(v_{\mathrm{in}},v_{\mathrm{out}})$ represents processing at $v$; its capacity per slot is $N_v$ in rate units. The \emph{green} link represents forwarding through $v$ without processing; green links are not capacity-constrained and have zero price. We write $G = (V_{\mathrm{aug}}, \mathcal{E})$ for the augmented graph where $V_{\mathrm{aug}}$ denotes the set of augmented vertices and $\mathcal{E} = E_0 \cup E_{\mathrm{proc}} \cup E_{\mathrm{tr}}$ is the edge set, with $E_{\mathrm{proc}}$ containing the red links and $E_{\mathrm{tr}}$ the green links. In edge and resource expressions below, physical connections in $G$ retain their underlying link identifiers in $E_0$; both traversal directions refer to the same capacity resource. 
The set of capacity resources is defined as
\begin{equation}
\mathcal{R} := E_0 \cup E_{\text{proc}},
\end{equation}
where each resource $r \in \mathcal{R}$ has capacity $C_r$ per slot (i.e., $C_r = C_e$ for a physical link $e \in E_0$, and $C_r = N_v$ for the red link of node $v \in V_c$). We write $C=(C_r)_{r\in\mathcal R}$ for the capacity vector.

\paragraph{Demands}
A service demand $d = (a_d, s_d, t_d, h_d, \tau_d, L_d)$ arrives at slot $a_d$. It asks for rate $h_d > 0$ from source $s_d$ to destination $t_d$ with computing capacity $h_d$ at one computing node, subject to a latency bound $L_d$. The demand remains active during slots $I_d = \{a_d, \dots, a_d + \tau_d - 1\}$ with duration $\tau_d \in \mathbb{Z}_{\ge 1}$. A demand occupies its resources only in its active slots $I_d$ and releases them afterwards. We write $\beta_{dt} := \mathbf{1}\{t \in I_d\}$ and $p_d := h_d \tau_d > 0$ for its value. Demands arrive during the first $H$ slots, and the slot set $T$ covers all active slots of demands arriving in the first $H$ slots. One unit of admitted traffic consumes one unit of capacity on every capacity resource of its selected route.

\paragraph{Online information}
When $d$ arrives, its routing and capacity requirements are known, whereas future demands are not. We assume the demand duration $\tau_d$ is also known upon arrival. For both models, the admission decision and the selected configuration are fixed at arrival: an admitted demand is not migrated, re-optimized, or preempted. The arrival sequence is arbitrary and finite.

\paragraph{Path latency}
Each physical link $e$ has a fixed latency $\ell_e \ge 0$. The latency of a path $P$ is $\ell(P) = \sum_{e \in E(P) \cap E_0} \ell_e$, where $E(P)$ denotes the set of edges traversed by $P$; virtual links add no latency. This latency metric measures link propagation delay. A path satisfies the latency bound if $\ell(P) \le L_d$.

\begin{table}[t]
\centering
\caption{Core Notation}
\label{tab:notation}
\footnotesize
\renewcommand{\arraystretch}{1.04}
\setlength{\tabcolsep}{3pt}
\begin{tabular}{@{}>{\raggedright\arraybackslash}p{0.31\columnwidth}>{\raggedright\arraybackslash}p{0.65\columnwidth}@{}}
\toprule
Symbol & Meaning \\
\midrule
$G_0=(V_0,E_0)$ & Physical network: nodes and physical links \\
$G=(V_{\mathrm{aug}},\Ecal)$ & Augmented network with processing and transit links \\
$\Vcomp\subseteq V_0$ & Set of computing nodes \\
$\mathcal R=E_0\cup E_{\mathrm{proc}}$ & Capacity resources: physical links and red links \\
$C_r$ & Per-slot capacity of $r\in\mathcal R$ ($C_e$ for link $e$, $N_v$ for node $v$) \\
$T$, $H$ & Resource-accounting slots; number of arrival slots \\
$d=(a_d,s_d,t_d,h_d,\tau_d,L_d)$ & Demand: arrival slot, source, destination, rate, duration, latency bound \\
$I_d$, $\beta_{dt}$ & Active slots; $\beta_{dt}=\mathbf 1\{t\in I_d\}$ \\
$p_d=h_d\tau_d$ & Value of admitting demand $d$ \\
$\ell_e$, $\ell(P)$ & Physical-link and path propagation latency \\
$\Qd$, $q$ & Candidate configurations: protected pairs (M1); scenario configurations (M2) \\
$P_q^{(1)}$, $P_q^{(2)}$ & Primary and backup service paths in M1 \\
$F$, $f_0$, $P_q^f$ & Operating scenarios (normal $f_0$); route of $q$ in scenario $f$ \\
$\delta_{rdq}$, $\Delta_{dq}$ & Resource incidence in M1; resource count $\sum_r\delta_{rdq}$ \\
$\delta^f_{rdq}$, $\Deltabar_{dq}$ & Scenario incidence in M2; resource count across scenarios $\sum_f\sum_r\delta^f_{rdq}$ \\
$\load_{r,t}$, $\load^f_{r,t}$ & Aggregate resource load in slot $t$ (dedicated or scenario $f$) \\
$R^{\mathrm{sh}}_{r,t}$ & Shared reservation, $\max_{f\in F}\load^f_{r,t}$ \\
$y_{dq}$ & Binary admission variable; relaxed to $[0,1]$ in the LP \\
$x_{rt}$, $x^f_{rt}$, $z_d$ & Resource prices and demand dual variable \\
$\cd(q)$, $\csd(q)$, $q^\star$ & Dedicated and scenario configuration costs; minimizing configuration \\
$\ALG$ & Online accepted value \\
$\OPTlp$, $\OPToff$, $\OPTscen(C)$ & Dedicated LP and integer optima; scenario LP optimum \\
$\eta$ & RiskGuard update parameter \\
\bottomrule
\end{tabular}
\end{table}

\subsection{Protection Configurations and Failure Model}
\label{sec:srlg}
\label{par:l2}

A physical-link failure disables the link in both directions. Failures of the source $s_d$ or destination $t_d$ are excluded, since no route survives them.

\subsubsection{Dedicated Protection (M1)}
In M1, a configuration is a protected pair of service paths, each with its own computing node. The following definition and assumption apply to M1.
\begin{definition}[Legal protected pair]
\label{def:protected_pair}
For a demand $d$, a candidate protected pair $q = (P_q^{(1)}, P_q^{(2)}) \in Q_d$ consists of two simple paths from $s_d$ to $t_d$ in $G$. Each path $P_q^{(i)}$ ($i \in \{1, 2\}$) traverses exactly one red processing link corresponding to computing node $v_q^{(i)}$, while satisfying the latency bound $L_d$. The two paths are physical-link disjoint, sharing no edges in $E_0$.
\end{definition}

\begin{assumption}[Distinct computing nodes]
\label{ass:a1}
Every candidate pair $q \in Q_d$ uses distinct computing nodes, i.e., $v_q^{(1)} \neq v_q^{(2)}$.
\end{assumption}

We write $\delta_{rdq} \in \{0, 1\}$ as the indicator that capacity resource $r \in \mathcal{R}$ is used by pair $q$ of demand $d$. Its resource count (the number of capacity resources used by the pair) is defined as $\Delta_{dq} := \sum_{r \in \mathcal{R}} \delta_{rdq} = |E(P_q^{(1)}) \cap \mathcal{R}| + |E(P_q^{(2)}) \cap \mathcal{R}|$, where $\Delta_{dq} \ge 2$ holds because each pair traverses two distinct red processing links.

Physical-link disjointness allows one path of a protected pair to survive the failure of any single physical link on the other. \Cref{ass:a1} allows one path to survive a processing-module failure at the other path's computing node, provided forwarding through that node continues.

\subsubsection{Shared Protection (M2)}
Let $F=\{f_0,f_1,\dots,f_{|F|-1}\}$ be mutually exclusive operating scenarios; $f_0$ is normal operation, and each $f_k$, $k\ge1$, declares a set of failed resources. M2 specifies a service route for each operating scenario.

\begin{definition}[Legal scenario configuration in M2]
\label{def:scenario-config}
For a demand $d$, a scenario configuration $q=(P_q^f)_{f\in F}$ fixes a simple path from $s_d$ to $t_d$ in $G$ and its computing node for every scenario. Each path $P_q^f$ traverses exactly one red processing link, satisfies $L_d$, and avoids every resource that fails in $f$. The set $\Qd$ contains the candidate scenario configurations of $d$.
\end{definition}

When the operating scenario changes, an admitted demand follows the route prescribed for that scenario by its selected configuration.

For each scenario, define
\begin{equation}\label{eq:3x1}
\delta^f_{rdq}:=\mathbf 1\{r\in E(P_q^f)\cap\mathcal R\},
\qquad
\Deltabar_{dq}:=\sum_{f\in F}\sum_{r\in\mathcal R}\delta^f_{rdq},
\end{equation}
In M2, $\Deltabar_{dq}$ is the resource count across scenarios: the same resource is counted separately in each scenario in which it is used. For a nonempty collection of offered configurations, define
\[
\Deltabar_{\max}:=\max_{d,q}\sum_{f\in F}\sum_{r\in\mathcal R}\delta^f_{rdq}.
\]
Then $1\le\Deltabar_{dq}\le\Deltabar_{\max}$ for every offered configuration.

A declared failure may affect a single link or multiple links in a shared-risk link group (SRLG). The set $F$ defines the protection scope of M2. Configuration feasibility is determined by the service-route requirements and failed resources in each scenario, allowing routes in different scenarios to share physical links and computing nodes.

For each demand in both models M1 and M2, $\Qd$ is a supplied polynomial-size set of legal, latency-feasible configurations. The online algorithms and offline programs use the same $\Qd$.
\begin{figure}[t]
  \centering
  \includegraphics[width=0.95\columnwidth]{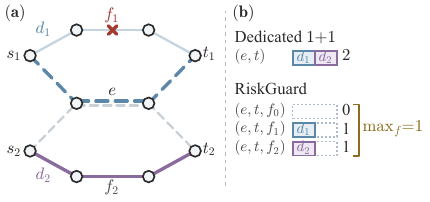}
\caption{Dedicated 1+1 vs. scenario-shared protection: (a) scenario-based route switching under an SRLG failure; (b) capacity tracking and physical reservation across scenarios.}
  \label{fig:scenario}
\end{figure}

\subsection{Resource Constraints}

\paragraph{Dedicated reservation (M1)}
Letting $y_{dq}\in\{0,1\}$ indicate whether demand $d$ is admitted on configuration $q$, an admitted demand reserves $h_d$ on both paths of its pair. The load on resource $r\in\mathcal{R}$ in slot $t$ is
\begin{equation}\label{eq:m1-load}
\load_{r,t}=\sum_d\sum_{q\in\Qd}h_d\,\beta_{dt}\,\delta_{rdq}\,y_{dq},
\end{equation}
subject to the capacity constraint $\load_{r,t}\le C_r$ for all $r\in\mathcal{R}$ and $t\in T$.

\paragraph{Shared reservation (M2)}
Under shared protection, an admitted demand reserves capacity according to the route activated in each scenario. The load on resource $r\in\mathcal{R}$ in slot $t$ under scenario $f\in F$ is
\begin{equation}\label{eq:m2-load}
\load^{f}_{r,t}=\sum_{d}\sum_{q\in\Qd} h_d\,\beta_{dt}\,\delta^{f}_{rdq}\,y_{dq}.
\end{equation}
The shared reservation across scenarios is $R^{\mathrm{sh}}_{r,t}=\max_{f\in F}\load^f_{r,t}$, subject to the capacity constraint $R^{\mathrm{sh}}_{r,t}\le C_r$ for all $r\in\mathcal{R}$ and $t\in T$.

\subsection{Optimization Formulation}

The offline benchmark assumes full knowledge of all demands in advance and maximizes total accepted value under the original capacities.

\paragraph{Dedicated protection (M1)}
Each column of the packing formulation represents a candidate protected pair $q\in\Qd$. The offline integer linear program (ILP) is
\begin{subequations}\label{eq:ip}
\begin{align}
\max_{y}\ & \sum_d p_d \sum_{q\in\Qd} y_{dq} \label{eq:ip-obj}\\
\text{s.t.}\ & \sum_{q\in\Qd} y_{dq} \le 1, && \forall d, \label{eq:c1}\\
& \sum_d\sum_{q\in\Qd} h_d\beta_{dt}\delta_{rdq}y_{dq} \le C_r, && \forall r\in\mathcal{R},\ \forall t, \label{eq:c2}\\
& y_{dq} \in \{0,1\}, && \forall d,\ \forall q\in\Qd. \label{eq:ip-int}
\end{align}
\end{subequations}
Let $\OPToff$ denote the optimal integer value of~\eqref{eq:ip}. Its linear programming (LP) relaxation replaces~\eqref{eq:ip-int} with $y_{dq}\in[0,1]$, with optimal value $\OPTlp \ge \OPToff$. With dual variables $z_d\ge0$ and $x_{rt}\ge0$, the dual program is
\begin{subequations}\label{eq:dual}
\begin{align}
\min_{z,x}\ & \sum_d z_d + \sum_{r,t} C_r x_{rt} \label{eq:d-obj}\\
\text{s.t.}\ & z_d + h_d\sum_{r,t}\beta_{dt}\delta_{rdq}x_{rt} \ge p_d, && \forall d,\ \forall q\in\Qd. \label{eq:d1}
\end{align}
\end{subequations}

\paragraph{Shared protection (M2)}
Under shared protection, capacity constraints are enforced per scenario row. The corresponding offline integer linear program is
\begin{subequations}\label{eq:slp}
\begin{align}
\max_{y}\ & \sum_d p_d \sum_{q\in\Qd} y_{dq} \label{eq:slp-obj}\\
\text{s.t.}\ & \sum_{q\in\Qd} y_{dq} \le 1, && \forall d, \label{eq:scen-demand}\\
& \sum_d\sum_{q\in\Qd} h_d\beta_{dt}\delta^f_{rdq}y_{dq} \le C_r, && \forall r\in\mathcal{R},\ \forall t,\ \forall f\in F, \label{eq:scen-cap}\\
& y_{dq} \in \{0,1\}, && \forall d,\ \forall q\in\Qd. \label{eq:scen-int}
\end{align}
\end{subequations}
Its linear programming (LP) relaxation replaces~\eqref{eq:scen-int} with $y_{dq}\in[0,1]$, with optimal value $\OPTscen(C)$. With dual variables $z_d\ge0$ and $x^f_{rt}\ge0$, the dual program is
\begin{subequations}\label{eq:sd}
\begin{align}
\min_{z,x}\ & \sum_d z_d + \sum_{r,t,f} C_r x^f_{rt} \label{eq:sd-obj}\\
\text{s.t.}\ & z_d + h_d\sum_{r,t,f}\beta_{dt}\delta^f_{rdq}x^f_{rt} \ge p_d, && \forall d,\ \forall q\in\Qd. \label{eq:scen-dual}
\end{align}
\end{subequations}
The sum over $f$ in~\eqref{eq:sd-obj} and~\eqref{eq:scen-dual} arises directly from LP duality, even though physical reservation takes the maximum across scenarios.

\section{Algorithms and Performance Guarantees}
\label{sec:algoguar}
\subsection{Online Algorithms}
\label{sec:algo}

Each capacity resource $r\in\mathcal R$ carries a price $x_{rt}\ge0$ in every slot $t$. A price is an internal weight per unit of occupied capacity.
The cost of configuration $q\in\Qd$ for demand $d$ is the weighted sum of the resources it holds over all active slots:
\begin{equation}\label{eq:cost}
\cd(q):=h_d\sum_{r\in\mathcal R}\sum_{t}\beta_{dt}\,\delta_{rdq}\,x_{rt}.
\end{equation}

\subsubsection{Tight-Dual OPSR}
\Cref{alg:opsr} presents our online algorithm for dedicated protection. Upon the arrival of demand $d$, it selects a minimum-cost candidate pair $q^\star\in\argmin_{q\in\Qd}\cd(q)$ and sets $\cd := \cd(q^\star)$. If $\cd < p_d$, the demand is admitted on $q^\star$ and the prices of all capacity resources it holds are updated; otherwise, $d$ is rejected.

\begin{algorithm}[t]
\caption{Tight-Dual OPSR}
\label{alg:opsr}
\begin{algorithmic}[1]
\STATE Initialize $x_{rt}\leftarrow0$ for all $(r,t)\in\mathcal R\times T$, $z_d\leftarrow0$.
\FOR{each arriving demand $d$}
  \IF{$\Qd=\varnothing$}
    \STATE reject $d$; \textbf{continue}
  \ENDIF
  \STATE Choose $q^\star\in\argmin_{q\in\Qd}\cd(q)$ under a fixed total order on $\Qd$;\quad $\cd \leftarrow \cd(q^\star)$
  \IF{$\cd < p_d$}
    \STATE admit $d$ on $q^\star$;\quad $z_d \leftarrow p_d - \cd$
    \FORALL{$r\in\mathcal R$ with $\delta_{rd,q^\star}=1$ and $t\in I_d$}
      \STATE $x_{rt}\leftarrow x_{rt}\bigl(1+\tfrac{h_d}{C_r}\bigr) + \tfrac{h_d}{C_r\Delta_{d,q^\star}}$
    \ENDFOR
  \ELSE
    \STATE reject $d$ ($z_d\leftarrow0$, no update)
  \ENDIF
\ENDFOR
\end{algorithmic}
\end{algorithm}

The demand dual variable $z_d=p_d-\cd$ is used in the dual analysis. For each fixed resource-slot pair $(r,t)$, the price $x_{rt}$ is nondecreasing as demands are processed, because every update in \Cref{alg:opsr} adds a nonnegative increment and rejection leaves prices unchanged.

\subsubsection{RiskGuard}
\label{sec:alg-riskguard}
For shared protection, RiskGuard maintains scenario-specific prices $x^f_{rt}\ge0$ according to the scenario dual~\eqref{eq:sd}. For $\eta>0$, the cost of a scenario configuration $q\in\Qd$ is defined as the weighted sum of its scenario-resource prices across all operating scenarios:
\begin{equation}\label{eq:cost-scen}
\csd(q) := h_d\sum_{r\in\mathcal R}\sum_{t}\sum_{f\in F}\beta_{dt}\,\delta^f_{rdq}\,x^f_{rt}.
\end{equation}
As shown in \Cref{alg:riskguard}, upon the arrival of demand $d$, RiskGuard selects a minimum-cost candidate $q^\star\in\argmin_{q\in\Qd}\csd(q)$ and sets $c_d\leftarrow\csd(q^\star)$. If $c_d<p_d$, the demand is admitted on $q^\star$, the demand dual variable is updated as $z_d\leftarrow p_d-c_d$, and the used scenario-resource prices undergo a multiplicative-additive update whose additive term is scaled by $\eta$; otherwise, $d$ is rejected. Changing $\eta$ affects subsequent prices and admission decisions, so accepted value need not vary monotonically with $\eta$.

\begin{algorithm}[t]
\caption{RiskGuard-$\eta$}
\label{alg:riskguard}
\begin{algorithmic}[1]
\STATE Initialize $x^{f}_{rt}\leftarrow0$ for all $(r,t,f)\in\mathcal R\times T\times F$ and $z_d\leftarrow0$.
\FOR{each arriving demand $d$}
  \IF{$\Qd=\varnothing$}
    \STATE reject $d$; \textbf{continue}
  \ENDIF
  \STATE Choose $q^\star\in\argmin_{q\in\Qd}\csd(q)$ under a fixed total order on $\Qd$;\quad $c_d\leftarrow\csd(q^\star)$
  \IF{$c_d<p_d$}
    \STATE admit $d$ on $q^\star$;\quad $z_d\leftarrow p_d-c_d$
    \FORALL{$(r,t,f)$ with $\delta^f_{rdq^\star}=1$ and $t\in I_d$}
      \STATE $x^{f}_{rt}\leftarrow x^{f}_{rt}\bigl(1+\tfrac{h_d}{C_r}\bigr)
      +\eta\,\tfrac{h_d}{C_r\Deltabar_{d,q^\star}}$
    \ENDFOR
  \ELSE
    \STATE reject $d$ ($z_d\leftarrow0$, no update)
  \ENDIF
\ENDFOR
\end{algorithmic}
\end{algorithm}

As in Tight-Dual OPSR, scenario prices are nondecreasing as demands are processed.

\subsubsection{Strict-RiskGuard}
\label{sec:alg-strict}
Strict-RiskGuard enforces the original capacities in M2. On each arrival, its capacity filter produces the set $Q_d^{\mathrm S}$ of candidates that fit the residual capacity across all active slots and scenarios:
\begin{equation}\label{eq:4x1}
Q_d^{\mathrm{S}}=\{q\in\Qd:\load^f_{r,t}+h_d\beta_{dt}\delta^f_{rdq}\le C_r,\ \forall r,t,f\},
\end{equation}
If $Q_d^{\mathrm{S}}=\varnothing$, the demand is rejected. Otherwise, Strict-RiskGuard admits $d$ on the minimum-cost member of $Q_d^{\mathrm{S}}$, evaluated via~\eqref{eq:cost-scen}, and updates prices using \Cref{alg:riskguard} with $\eta=1$.

A demand is admitted whenever a capacity-feasible configuration exists, and dual prices rank the feasible configurations.

\subsubsection{Strict-TD}
\label{sec:alg-strict-td}
Strict-TD enforces the original capacities in M1. On each arrival, it filters protected pairs by their joint primary-and-backup resource requirements over all active slots. If no feasible pair remains, it rejects the demand; otherwise, it admits the demand on the minimum-cost feasible pair under~\eqref{eq:cost} and updates prices using \Cref{alg:opsr}. Prices rank feasible pairs, without a separate value--cost admission threshold. The Tight-Dual competitive guarantee applies to the value-threshold rule in \Cref{alg:opsr}.

\subsection{Competitive Analysis}
\label{sec:analysis}

\subsubsection{\texorpdfstring{Tight $\half$ competitiveness}{Tight one-half competitiveness}}

\begin{theorem}[$\half$ LP-competitive]
\label{thm:half}
Suppose Line~6 in \Cref{alg:opsr} returns an exact minimizer $q^\star\in\argmin_{q\in\Qd}\cd(q)$. Then on every finite arrival sequence,
\begin{equation}\label{eq:5x1}
\ALG \;\ge\; \half\,\OPTlp \;\ge\; \half\,\OPToff ,
\end{equation}
where $\ALG=\sum_{d\in A} p_d$ and $A$ is the set of admitted demands. The bound is bicriteria: capacities may be violated during execution by the factor controlled in \Cref{thm:cap}.
\end{theorem}

\begin{proof}
Let $D:=\sum_d z_d+\sum_{r,t}C_r x_{rt}$ be the dual objective~\eqref{eq:d-obj}.

\emph{Step~(i): $\Delta D=2\Delta\ALG$ per demand.} When $d$ is admitted, $\Delta\ALG=p_d$ and $\Delta z_d=p_d-\cd$ (Line~8 of \Cref{alg:opsr}). For each $r\in\mathcal R$ with $\delta_{rd,q^\star}=1$ and $t\in I_d$, the Line~10 update gives:
\begin{equation}\label{eq:ax1}
C_r\Delta x_{rt}=C_r\Bigl[\tfrac{h_d}{C_r}x_{rt}+\tfrac{h_d}{C_r\Delta_{d,q^\star}}\Bigr]=h_dx_{rt}+\tfrac{h_d}{\Delta_{d,q^\star}}.
\end{equation}
Summing over those $(r,t)$ gives:
\begin{align}
  \sum_{r,t}C_r\Delta x_{rt}
  &=\underbrace{h_d\!\!\sum_{r:\delta=1}\sum_{t\in I_d}\!\! x_{rt}}_{=\,\cd}
  +\frac{h_d}{\Delta_{d,q^\star}}\underbrace{\sum_{r:\delta=1}\sum_{t\in I_d}\!\!1}_{=\,\tau_d\Delta_{d,q^\star}}\\
  &=\cd+h_d\tau_d=\cd+p_d.
\end{align}
Hence $\Delta D=(p_d-\cd)+(\cd+p_d)=2p_d=2\Delta\ALG$. 

On a rejection, $\Delta\ALG=0$, $\Delta z_d=0$, and there is no $x$-update, so $\Delta D=0$. Summing over all demands yields $D_{\mathrm{final}}=2\,\ALG$.

\emph{Step~(ii): final dual feasibility.} We show $z_d^{\mathrm{final}}+\cd^{\mathrm{final}}(q)\ge p_d$ for all $d$ and all $q\in\Qd$. Because $\cd(q)=h_d\sum_{r,t}\beta_{dt}\delta_{rdq}x_{rt}$ is a nonnegative-coefficient linear function of $\{x_{rt}\}$, price monotonicity ensures that $\cd(q)$ is nondecreasing in time for every fixed $q$.
\begin{itemize}
\item \emph{Case A ($d$ admitted).} Let $x^{\mathrm{acc}}$ be the prices at admission. Exact minimization gives $\cd^{\mathrm{acc}}(q)\ge\cd^{\mathrm{acc}}(q^\star)=\cd$ for every $q\in\Qd$. By price monotonicity, $\cd^{\mathrm{final}}(q)\ge\cd^{\mathrm{acc}}(q)\ge\cd$. Substituting $z_d^{\mathrm{final}}=p_d-\cd$ gives:
\begin{equation}\label{eq:ax2}
z_d^{\mathrm{final}}+\cd^{\mathrm{final}}(q)\ge(p_d-\cd)+\cd=p_d.
\end{equation}
\item \emph{Case B ($d$ rejected).} If $\Qd=\varnothing$, there is no dual constraint for $d$ and the claim is vacuous. Otherwise let $x^{\mathrm{arr}}$ be the prices at arrival; the rejection test gives $\cd^{\mathrm{arr}}(q^\star)\ge p_d$ for the arrival-time minimizer $q^\star$, hence $\cd^{\mathrm{arr}}(q)\ge p_d$ for all $q\in\Qd$. By price monotonicity, $\cd^{\mathrm{final}}(q)\ge p_d$, and $z_d^{\mathrm{final}}=0$, so the constraint holds.
\end{itemize}

\emph{Step~(iii): weak duality.} Since $(z^{\mathrm{final}},x^{\mathrm{final}})$ is dual-feasible, weak LP duality gives $\OPTlp\le D_{\mathrm{final}}=2\,\ALG$, i.e.\ $\ALG\ge\half\OPTlp\ge\half\OPToff$.
\end{proof}

When applied to the same protected candidate set and packing LP, the RINP-style analysis~\cite{rinp2024} with $z_d=p_d$ gives a $\third$ guarantee. Tight-Dual OPSR uses minimum-cost selection and $z_d=p_d-\cd$ to obtain the $\half$ guarantee proved above.

\subsubsection{Bicriteria capacity violation}
\Cref{thm:half} permits transient violations of~\eqref{eq:c2}; \Cref{thm:cap} bounds them. Here $\log$ denotes the natural logarithm. For a capacity resource $r\in\mathcal R$ used by at least one candidate pair, let $\alpha_r=\max_{d,q:\,\delta_{rdq}=1}h_d$, $\gamma_r=\max_{d,q:\,\delta_{rdq}=1}\tau_d$, $\Delta_r=\max_{d,q:\,\delta_{rdq}=1}\Delta_{dq}$, and assume $h_d\le C_r$ for every demand that can use $r$. Define $W_r:=\bigl(C_r[(1+\alpha_r/C_r)^{1/\alpha_r}-1]\bigr)^{-1}$. In the scaling $C_r\to\infty$ with $\alpha_r/C_r\to0$, one has $W_r\to1$.

\begin{theorem}[Capacity violation]
\label{thm:cap}
Under the above assumptions, for every time slot $t$ and every candidate-used resource $r\in\mathcal R$,
\begin{equation}\label{eq:5x2}
\frac{\load_{r,t}}{C_r} \;\le\; \Wt_r\,\log\!\bigl(\Delta_r(2\gamma_r+1)+1\bigr),
\end{equation}
where $\Wt_r:=\bigl(C_r\log(1+\tfrac{1}{W_rC_r})\bigr)^{-1}$. As $C_r\to\infty$ with $\alpha_r/C_r\to0$, $\Wt_r-W_r=o(1)$ and both factors tend to $1$.
\end{theorem}

If $\Delta_r,\gamma_r\le |V_{\mathrm{aug}}|^K$ for a constant $K$, this capacity bound has a uniform $O(\log|V_{\mathrm{aug}}|)$ form, using $\Wt_r\le 1/\log 2$ under $h_d\le C_r$.

\begin{proof}
Fix an arbitrary capacity resource $r\in\mathcal R$ used by at least one candidate pair. For each update below, write $\delta:=\delta_{rd,q^\star}$ for the selected pair's incidence on $r$. 

\emph{Upper bound from the admission test.} Consider the price $x_{rt}(\mathrm{start})$ before an update triggered by an admitted demand $d$. Since $d$ is admitted, the nonnegativity of resource prices gives $h_d x_{rt}(\mathrm{start}) \le \cd(q^\star) < p_d = h_d\tau_d$, implying $x_{rt}(\mathrm{start}) < \tau_d \le \gamma_r$. Then, with $h_d \le C_r$ and $\Delta_{d,q^\star}\ge 1$, the Line~10 update gives:
\begin{equation}\label{eq:upper-bound}
x_{rt} = x_{rt}(\mathrm{start})\Bigl(1 + \frac{h_d}{C_r}\Bigr) + \frac{h_d}{C_r\Delta_{d,q^\star}} \le 2\gamma_r + 1.
\end{equation}

\emph{Shifted lower bound.} Let $\theta:=1+\tfrac{1}{W_rC_r}$ and define an auxiliary sequence $x'_{rt}$ by $x'_{rt}(0)=0$ and, on each admitted demand using $(r,t)$,
\begin{equation}\label{eq:appb-aux}
x'_{rt}\leftarrow x'_{rt}\theta^{h_d\delta}+\tfrac{1}{\Delta_r}(\theta^{h_d\delta}-1),
\end{equation}
Thus, $x'_{rt}+\tfrac{1}{\Delta_r}$ grows purely multiplicatively. Since $u\mapsto(1+u/C_r)^{1/u}$ is decreasing for $u>0$, the choice $\theta=(1+\alpha_r/C_r)^{1/\alpha_r}$ guarantees $\theta^u\le 1+u/C_r$ for all $u=h_d\delta\le\alpha_r$.

We show $x_{rt}\ge x'_{rt}$ by induction. The base case holds at zero. Using $x_{rt}\ge x'_{rt}$, $\theta^u\le 1+u/C_r$, and $\Delta_r\ge\Delta_{d,q^\star}$ gives:
\begin{equation}
x'_{rt}\theta^u + \frac{\theta^u-1}{\Delta_r} \le x_{rt}\Bigl(1+\frac{u}{C_r}\Bigr) + \frac{u}{C_r\Delta_{d,q^\star}},
\end{equation}
which matches the Line~10 update and proves that $x_{rt}\ge x'_{rt}$ holds after every update.

\emph{Combination and capacity bound.} Expanding~\eqref{eq:appb-aux} with $x'_{rt}(0)=0$ gives:
\begin{equation}\label{eq:ax4}
\bigl(1+\tfrac{1}{W_rC_r}\bigr)^{\load_{r,t}} = \Delta_r x'_{rt} + 1 \le \Delta_r(2\gamma_r+1) + 1.
\end{equation}
Taking logarithms yields~\eqref{eq:5x2}.
\end{proof}

\subsubsection{Scenario-expanded RiskGuard guarantees}
If every candidate set is empty, both the online and offline values are zero and no capacity is used. Otherwise, let $\tau_{\max}:=\max_d\tau_d$ and use $\Deltabar_{\max}$ defined in \Cref{sec:srlg}. Assume $h_d\le C_r$ whenever $\delta^f_{rdq}=1$.

\begin{theorem}[Value and capacity bounds for RiskGuard-$\eta$]
\label{thm:riskguard}
For every $\eta>0$, RiskGuard with exact minimum-cost candidate selection admits total value $\ALGsub{\eta}$ and satisfies
\begin{equation}\label{eq:5x3}
\ALGsub{\eta}\ge\frac{1}{1+\eta}\OPTscen(C),\;\;
\frac{\load^f_{r,t}}{C_r}<\rho_\eta\ \ \forall r\in\mathcal R,t,f,
\end{equation}
where
\begin{equation}\label{eq:5x4}
\rho_\eta:=\log_2\!\left[1+\Deltabar_{\max}
\left(1+\frac{2\tau_{\max}}{\eta}\right)\right].
\end{equation}
Consequently, the shared reservation of every physical or computing resource satisfies $R^{\mathrm{sh}}_{r,t}=\max_f\load^f_{r,t}<\rho_\eta C_r$.
\end{theorem}

\begin{proof}
\emph{Competitive ratio.} Let $D^{\mathrm{S}}:=\sum_d z_d+\sum_{r,t,f}C_r x^f_{rt}$ be the scenario dual objective~\eqref{eq:sd-obj}.

When $d$ is admitted on $q^\star$, $\Delta\ALGsub{\eta}=p_d$ and $\Delta z_d=p_d-c_d$. Summing the Line~10 price update in \Cref{alg:riskguard} over the used resource-slot-scenario triples gives:
\begin{align}
\sum_{r,t,f}C_r\Delta x^f_{rt}
&=h_d\sum_{r,t,f}\beta_{dt}\delta^f_{rdq^\star}x^f_{rt} \nonumber\\
&\quad+\frac{\eta h_d}{\Deltabar_{d,q^\star}}
  \sum_{r,t,f}\beta_{dt}\delta^f_{rdq^\star}\\
&=c_d+\eta h_d\tau_d=c_d+\eta p_d.
\end{align}
Hence $\Delta D^{\mathrm{S}}=(p_d-c_d)+(c_d+\eta p_d)=(1+\eta)p_d=(1+\eta)\Delta\ALGsub{\eta}$.

Rejection leaves the dual objective unchanged, so summing over all demands yields $D^{\mathrm{S}}_{\mathrm{final}}=(1+\eta)\ALGsub{\eta}$.

The arguments for admitted and rejected demands in the proof of \Cref{thm:half} apply to the scenario dual~\eqref{eq:sd}: RiskGuard also selects a minimum-cost configuration, sets $z_d=p_d-c_d$ upon admission, and maintains nondecreasing prices. Thus the final dual is feasible, and weak duality gives $\OPTscen(C)\le D^{\mathrm{S}}_{\mathrm{final}}=(1+\eta)\ALGsub{\eta}$.

\emph{Capacity bound.} We use the price upper- and lower-bound approach of \Cref{thm:cap}, fixing a resource-slot-scenario triple $(r,t,f)$. If it receives no admitted demand, its load is zero. Otherwise, list the admitted demands using it as $d_1,\ldots,d_m$ in update order. Let $q_i$ be the selected configuration of $d_i$, and write $h_i=h_{d_i}$ and $\tau_i=\tau_{d_i}$. Set $a_i:=h_i/C_r\in(0,1]$, $\Deltabar_i:=\Deltabar_{d_iq_i}$, $\nu_r:=\sum_i a_i=\load^f_{r,t}/C_r$, and let $x_i$ be the price after update $i$ ($x_0=0$). The update obeys
\begin{equation}\label{eq:5x5}
x_i=(1+a_i)x_{i-1}+\eta\,a_i/\Deltabar_i.
\end{equation}
The last admission gives $x_{m-1}<\tau_m\le\tau_{\max}$; hence~\eqref{eq:5x5}, with $a_m\le1$ and $\Deltabar_m\ge1$, bounds the final price by $x_m<2\tau_{\max}+\eta$.

For the lower bound, $\Deltabar_i\le\Deltabar_{\max}$ gives:
\begin{equation}\label{eq:ax5}
x_i+\frac{\eta}{\Deltabar_{\max}}
\ge(1+a_i)\left(x_{i-1}+\frac{\eta}{\Deltabar_{\max}}\right).
\end{equation}
Using $x_0=0$ and $1+a_i\ge2^{a_i}$ for $a_i\in[0,1]$ gives:
\begin{equation}\label{eq:ax6}
x_m\ge\frac{\eta}{\Deltabar_{\max}}
\left(\prod_i(1+a_i)-1\right)
\ge\frac{\eta}{\Deltabar_{\max}}(2^{\nu_r}-1).
\end{equation}

The two price bounds imply $\nu_r<\rho_\eta$ as defined in~\eqref{eq:5x4}, and therefore $R^{\mathrm{sh}}_{r,t}=\max_{f\in F}\load^f_{r,t}<\rho_\eta C_r$.
\end{proof}

\begin{theorem}[Value and capacity bounds for Strict-RiskGuard]
\label{thm:strict}
Suppose a known $0\le\epsilon<1$ satisfies $h_d\le\epsilon C_r$ whenever any $q\in\Qd$ uses resource $r$ in any scenario. Then Strict-RiskGuard is feasible under every original physical and computing capacity, and its accepted value $\ALGsub{\mathrm S}$ satisfies
\begin{equation}\label{eq:5x6}
\ALGsub{\mathrm{S}}\ge
\frac{1-\epsilon}{1-\epsilon+\tau_{\max}\Deltabar_{\max}}\,
\OPTscen(C).
\end{equation}
\end{theorem}

\begin{proof}
Capacity feasibility follows inductively from the admission filter~\eqref{eq:4x1}.

For each rejected demand $d$ and candidate $q\in\Qd$, choose a triple $b=b(d,q)=(r,t,f)$ used by $q$ at which admitting $q$ would exceed capacity. Write $C_b:=C_r$, and let $L_b^{\mathrm{arr}(d)}$ and $L_b^{\mathrm S}$ denote the reservations recorded at $b$ when $d$ arrives and after all arrivals, respectively. Reservations recorded for a fixed triple $b$ are nondecreasing over admission decisions, so $h_d\le\epsilon C_b$ gives:
\begin{equation}\label{eq:ax7}
L_b^{\mathrm S}
\ge L_b^{\mathrm{arr}(d)}
> C_b-h_d
\ge (1-\epsilon)C_b.
\end{equation}

Let $A$ and $J$ be the accepted and rejected demand sets, and let $y^\star$ solve the LP relaxation of~\eqref{eq:slp}. Group the rejected configurations by $b(d,q)$, and let $B$ collect these blocking triples. For each $b\in B$, all configurations in its group use $b$, so their total fractional load under $y^\star$ is at most $C_b$ by~\eqref{eq:scen-cap}. Using $p_d\le h_d\tau_{\max}$ and~\eqref{eq:ax7} gives:
\begin{equation}\label{eq:ax8}
\sum_{d\in J}\sum_{q\in\Qd}p_dy^\star_{dq}
\le\tau_{\max}\sum_{b\in B}C_b
\le\frac{\tau_{\max}}{1-\epsilon}\sum_{b\in B}L^{\mathrm{S}}_b.
\end{equation}

Dropping the restriction to $B$ and summing reservations over all triples, with $q_d$ the configuration selected for $d\in A$, gives:
\begin{equation}\label{eq:ax9}
\sum_b L^{\mathrm{S}}_b
=\sum_{d\in A}h_d\tau_d\Deltabar_{d,q_d}
\le\Deltabar_{\max}\ALGsub{\mathrm{S}}.
\end{equation}
The LP value from demands in $A$ is at most $\ALGsub{\mathrm S}$. Combining it with~\eqref{eq:ax8}--\eqref{eq:ax9} gives:
\begin{equation}\label{eq:ax10}
\OPTscen(C)\le\left(1+\frac{\tau_{\max}\Deltabar_{\max}}{1-\epsilon}\right)\ALGsub{\mathrm{S}},
\end{equation}
which rearranges to~\eqref{eq:5x6}.
\end{proof}

\subsection{Tightness and Online Lower Bounds}
\label{sec:lb}

\subsubsection{Tightness of Tight-Dual OPSR}

Consider the gadget $G^\star$ with four mutually edge-disjoint augmented paths $\pi_i=(s,u_i),(u_i,v_i),(v_i,t)$ ($i=1,\ldots,4$) from source $s$ to destination $t$. Each middle edge $(u_i,v_i)$ is the red processing link of a distinct computing node, and every physical and red link has unit capacity. Let $q_A=(\pi_1,\pi_2)$ and $q_B=(\pi_3,\pi_4)$, so each protected pair has $\Delta_{dq}=6$; the fixed total order of \Cref{alg:opsr} places $q_A$ first. Two unit demands ($h=\tau=p=1$) arrive sequentially in slot $t_0$ and both occupy $I_{d_1}=I_{d_2}=\{t_0\}$, with candidate sets $Q_{d_1}=\{q_A,q_B\}$ and $Q_{d_2}=\{q_A\}$.

\begin{proposition}[Analysis tightness]
\label{prop:lb}
On the constructed instance, Tight-Dual OPSR attains $\ALG=1$, while $\OPTlp=\OPToff=2$, with zero capacity violation. Combined with \Cref{thm:half}, this establishes a tight competitive ratio of $\half$ for Tight-Dual OPSR.
\end{proposition}

\begin{proof}
On $d_1$, both pairs cost zero and the fixed candidate order selects $q_A$. Admission ($0<1$) and the Line~10 update set, for every $r\in\mathcal R$ with $\delta_{r d_1 q_A}=1$,
\begin{equation}\label{eq:ax12}
x_{r,t_0}\leftarrow 0\cdot\bigl(1+\tfrac{1}{1}\bigr)+\tfrac{1}{1\cdot 6}=\tfrac{1}{6}.
\end{equation}
For $d_2$, $Q_{d_2}=\{q_A\}$ gives:
\[
c_{d_2}(q_A)
=\sum_{r\in\mathcal R}\delta_{r d_2 q_A}x_{r,t_0}
=6\cdot\tfrac16
=1=p_{d_2}.
\]
The admission test $c_d<p_d$ therefore rejects $d_2$, leaving
\[
\ALG=p_{d_1}=1,\qquad
\load_{r,t_0}=\delta_{r d_1 q_A}\le1=C_r
\quad(\forall r\in\mathcal R).
\]
The disjoint assignment $d_1\to q_B$, $d_2\to q_A$ is feasible. Since the total offered value is $2$,
\[
2\le\OPToff\le\OPTlp\le p_{d_1}+p_{d_2}=2,
\qquad
\frac{\ALG}{\OPTlp}=\half.
\]
\end{proof}

\subsubsection{Lower Bound under Hard Capacities}
Under hard capacities, the same network construction gives a worst-case bound for every deterministic online algorithm.

\begin{proposition}[Hard-capacity impossibility]
\label{prop:lb-hard}
In the hard-capacity OPSR model, for every deterministic online algorithm $\mathcal{A}$ there is an instance from the $G^\star$ family on which its accepted value satisfies $\ALGsub{\mathcal{A}}\le\half\,\OPToff$.
\end{proposition}

\begin{proof}
Fix a deterministic online algorithm $\mathcal A$ under the no-migration, no-preemption rule of \Cref{sec:model}. Offer $d_1$ with $Q_{d_1}=\{q_A,q_B\}$.

\emph{Case A ($d_1$ rejected).} End the sequence. Then
\[
\ALGsub{\mathcal A}=0,\qquad \OPToff=p_{d_1}=1.
\]

\emph{Case B ($d_1$ admitted).} Let $q\in\{q_A,q_B\}$ be the selected pair. Next, in the same slot $t_0$, offer a second unit demand with $Q_{d_2}=\{q\}$ and $I_{d_2}=\{t_0\}$. On every resource used by $q$,
\[
\load_{r,t_0}+h_{d_2}=1+1=2>C_r=1,
\]
so $d_2$ is rejected. Offline assigns $d_1$ to the other pair and $d_2$ to $q$, giving
\[
\ALGsub{\mathcal A}=1,\qquad
\OPToff=p_{d_1}+p_{d_2}=2.
\]
Both cases satisfy $\ALGsub{\mathcal A}\le\half\,\OPToff$.
\end{proof}

\subsection{Candidate Selection and Complexity}
\label{sec:oracle}

For a nonempty $\Qd$, Tight-Dual OPSR precomputes resource weights $w_r := h_d \sum_{t\in I_d} x_{rt}$ in $O(|\mathcal R|\,|I_d|)$ operations. The cost of each candidate is then evaluated via $\cd(q) = \sum_{r\in\mathcal R}\delta_{rdq}w_r$ in $O(\Delta_{dq})$ time. A linear scan over $\Qd$ yields the exact minimizer in $O(|\mathcal R|\,|I_d| + \sum_{q\in\Qd}\Delta_{dq})$ arithmetic and comparison operations. Since every legal pair consists of two simple paths, its resource count satisfies $\Delta_{dq} = O(|V_{\mathrm{aug}}|)$. 

Similarly, for RiskGuard, replacing $w_r$ with scenario-specific weights $w_r^f := h_d \sum_{t\in I_d} x_{rt}^f$ gives a total complexity of $O(|\mathcal R|\,|I_d|\,|F| + \sum_{q\in\Qd}\Deltabar_{dq})$.

\subsection{NP-Hardness of Candidate Generation}
\label{sec:candidate-hardness}

Finding a globally minimum-cost legal pair under additive latency is NP-hard. Embed a shortest weight-constrained path instance (Problem~ND30 in~\cite{gareyjohnson1979}) in one source-to-destination branch and add an edge-disjoint branch of fixed cost $c_0$ and feasible latency. Each branch contains a mandatory computing node (via a zero-cost, zero-latency red link) and shares no cross-edges with the other. A legal pair must utilize both branches, yielding
\[
\min_{q}\operatorname{cost}(q) = c_0 + \min_{P:\,\ell(P)\le L_d}\operatorname{cost}(P).
\]
Thus, generating the optimal pair is at least as hard as the embedded constrained-path problem. This intractability concerns only the global generation of candidates; our online OPSR framework operates over a supplied, polynomial-size candidate set $\Qd$ with the polynomial scanning complexity established above.

\begingroup
\raggedbottom
\setlength{\textfloatsep}{10pt plus 1pt minus 2pt}
\setlength{\floatsep}{8pt plus 1pt minus 2pt}
\setlength{\intextsep}{9pt plus 1pt minus 2pt}
\makeatletter
\renewcommand{\theparagraphdis}{\alph{paragraph}.}
\renewcommand{\@IEEEsectpunct}{.\ }
\renewcommand{\paragraph}{\@startsection{paragraph}{4}{2\parindent}%
  {0ex plus 0.1ex minus 0.1ex}{0ex}%
  {\normalfont\normalsize\bfseries\upshape\boldmath\color{black}}}
\makeatother

\section{Performance Evaluation}
\label{sec:eval}

We evaluate the accepted value, resource requirements, and offline gap of dedicated protection (M1) and scenario-shared protection (M2). We then replay the computed routes in a container network to check route execution and delivery during link-failure switching.

\subsection{Experimental Setup}
\label{sec:eval-setup}

\paragraph{Network and demands}
We use the GÉANT topology from SNDlib~\cite{sndlib2010}, comprising 22 nodes and 36 physical links, with 10 nodes providing computing services. Each physical link has 100 capacity units shared by both directions, and each computing node has 120 capacity units per slot. Demands arrive over 150 slots and cycle through 12 directed source--destination (SD) pairs. The number of arrivals per slot follows a Poisson distribution with mean $\lambda$. Traffic rates and demand durations are generated from normal and log-normal distributions, respectively. Each demand requires $h_d$ units of computing capacity and has value $p_d=h_d\tau_d$. Within each demand set, the online algorithms process demands in arrival-time order.

Using independent demand sets for calibration, we select three arrival intensities from the rejection-rate and accepted-value curves of Greedy for M1 and Scenario-Greedy for M2. They cover the onset of congestion through diminishing gains in accepted value: $\lambda\in\{10,16,24\}$ for M1 and $\lambda\in\{16,32,48\}$ for M2.

\begin{table}[!htbp]
\centering
\caption{Additional simulation settings.}
\label{tab:setup}
\footnotesize
\setlength{\tabcolsep}{3pt}
\begin{tabular}{@{}>{\raggedright\arraybackslash}p{0.30\columnwidth}>{\raggedright\arraybackslash}p{0.64\columnwidth}@{}}
\toprule
Item & Setting \\
\midrule
Traffic rate $h_d$ &
Normal: mean 5, std.\ 0.59; resample nonpositive values. \\

Demand duration $\tau_d$ &
Log-normal: log-space $(\mu,\sigma)=(0.974,0.5)$;
nearest-integer rounding, minimum 1 slot;
mean $\approx 3$ slots. \\

Scenarios (M2) &
$f_0$: normal operation; \newline
$f_1$: \texttt{hr1}--\texttt{si1} failure; \newline
$f_2$: \texttt{at1}--\texttt{hu1} failure; \newline
$f_3$: \texttt{ny1}--\texttt{uk1} failure. \tabularnewline

RiskGuard $\eta$ & $0.25,\ 0.5,\ 1,\ 2,\ 4$ \\
\bottomrule
\end{tabular}
\end{table}

\paragraph{Baselines and offline references}
We compare TD and Strict-TD with Greedy in M1, and RiskGuard and Strict-RiskGuard with Scenario-Greedy in M2. Both baselines admit whenever a configuration fits the remaining link and computing capacities; Scenario-Greedy checks every scenario and uses RiskGuard's shared-reservation model. To rank feasible configurations, they divide each resource requirement by that resource's capacity, sum over resources and active slots (also scenarios in M2), and select the smallest total.

Strict-TD and Strict-RiskGuard enforce the original link and computing capacities with an absolute tolerance of $10^{-9}$, whereas TD and RiskGuard may reserve more than those capacities. RiskGuard uses $\eta=1$ unless stated otherwise.

To test whether the value gain persists with matched resource budgets, we set each resource capacity to the larger of its original capacity and its peak usage in the TD or RiskGuard run:
\begin{equation}\label{eq:cmatch}
C^{\mathrm{match}}_r=\max\bigl\{C_r,\ \max_t\load_{r,t}\bigr\}.
\end{equation}
For M2, the maximum covers both time and scenarios. For each demand set, we rerun the corresponding Greedy baseline and offline models under this budget; Greedy($\Cmatch$) denotes Scenario-Greedy in M2.

We use the offline integer models and their LP relaxations to assess the gap to offline optimal value. Both know the full demand set and use the same candidates and specified capacities as the online comparison. We solve them with COPT, whose mixed-integer programming (MIP) solver uses a $1\%$ relative-gap threshold and a 60\,s limit, extended to 300\,s for M2 at $\lambda=32,48$. Some MIPs time out, while all LPs reach optimal status. The best feasible MIP value and LP optimum bound the offline integer optimum from below and above, giving the ratio intervals in \Cref{tab:offline-m1,tab:offline-m2}.

\paragraph{Metrics and experimental procedure}
Accepted value is the sum of admitted demand values, and rejection rate is the proportion of demands rejected. Relative value gain is the percentage improvement over the corresponding Greedy baseline. Additional capacity is the percentage increase over the original total capacity, calculated separately for link and computing resources.

In simulation, each load uses 15 independent demand sets, with identical demands and candidates across algorithms and identical scenarios for M2. We average values, rejection rates, and capacity increases across sets; relative gains are computed within each set before averaging. Error bars in the capacity plots and \Cref{fig:m2-eta}(b) denote 95\% confidence intervals across sets.

\subsection{M1: Dedicated Protection}
\label{sec:eval-m1}

\paragraph{Original capacities}
\Cref{fig:m1-value}(a) compares Strict-TD with Greedy at the original capacities, evaluating dedicated protection under a fixed resource budget. Strict-TD increases accepted value by $1.60\%$, $4.49\%$, and $5.86\%$ at $\lambda=10,16,24$, respectively. Strict-TD also reduces rejection rates across the tested loads, with no recorded capacity violations beyond the numerical tolerance. Thus the improvement is achievable without increasing capacity, and the relative value advantage grows across the tested loads.

\paragraph{Matched capacities}
\Cref{fig:m1-value}(b) compares TD with Greedy($\Cmatch$). TD increases accepted value by $4.66\%$, $5.27\%$, and $5.50\%$ at the three loads. At $\lambda=16$ and $24$, TD rejects more demands than Greedy($\Cmatch$) but obtains a higher total value. This observation is consistent with TD's selective admission rule: as resource prices rise, a demand is admitted only if its value exceeds its minimum configuration cost, while Greedy($\Cmatch$) admits every capacity-feasible demand.

\begin{figure}[!htbp]
  \centering
  \includegraphics[width=\columnwidth]{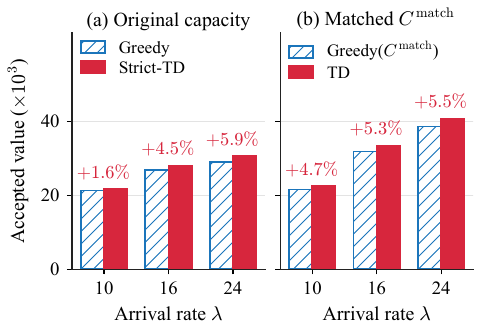}
  \caption{M1 accepted value: (a) original capacities; (b) matched capacities.}
  \label{fig:m1-value}
\end{figure}

\begin{samepage}
\Cref{fig:m1-cap} shows the additional capacity required by TD. At the highest tested load, $\lambda=24$, the mean increases in total link and computing capacity are $14.12\%$ and $5.82\%$, respectively. \Cref{thm:cap} provides a worst-case bound on each resource's occupancy ratio; observed occupancy remains below the corresponding bounds in all 45 formal runs. Under the same per-resource capacity budget, TD retains a value advantage over Greedy, as shown in \Cref{fig:m1-value}(b).
\par
\end{samepage}

\begin{figure}[!htbp]
  \centering
  \includegraphics[width=0.94\columnwidth]{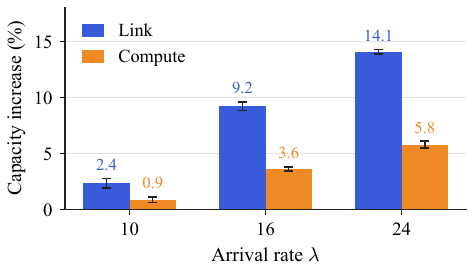}
  \caption{M1 capacity increase. Bars show means; error bars indicate 95\% confidence intervals.}
  \label{fig:m1-cap}
\end{figure}

\Cref{tab:offline-m1} shows that TD is close to the matched-capacity offline optimum at light load, attaining $99.73\%$--$100.00\%$ of its value at $\lambda=10$. At the original capacities, Strict-TD attains $96.06\%$--$96.77\%$. The ratios decline as load increases, but at $\lambda=24$, TD still attains at least $85.34\%$ of the matched-capacity optimum, while Strict-TD attains at least $84.43\%$ of the original-capacity optimum. TD thus attains a substantial fraction of offline value through candidate-cost evaluation and resource-price updates, without knowing future demands.

\begin{table}[H]
\centering
\caption{M1 online/offline value ratio bounds over 15 demand sets.}
\label{tab:offline-m1}
\small
\renewcommand{\arraystretch}{1.12}
\setlength{\tabcolsep}{3pt}
\begin{tabular*}{\columnwidth}{@{\extracolsep{\fill}}llcr@{}}
\toprule
Algorithm & Capacity & $\lambda$ & $V/\OPT$ bracket \\
\midrule
Strict-TD & Original & 10 & 96.06--96.77\% \\
          &          & 16 & 88.42--92.02\% \\
          &          & 24 & 84.43--88.55\% \\
\midrule
TD        & $\Cmatch$ & 10 & 99.73--100.00\% \\
          &           & 16 & 93.60--94.80\% \\
          &           & 24 & 85.34--89.27\% \\
\bottomrule
\end{tabular*}
\par\smallskip
\begin{minipage}{\columnwidth}
\footnotesize
$V/\OPT$ compares total online value with total offline integer-optimal value under the listed capacities. Bounds are $[\sum_i V_i/\sum_i U_i,\ \sum_i V_i/\sum_i I_i]$, where $V_i$, $I_i$, and $U_i$ are the online value, MIP incumbent, and LP upper bound for demand set $i$. These are not confidence intervals.
\end{minipage}
\end{table}
\FloatBarrier

\subsection{M2: Shared Protection}
\label{sec:eval-m2}

We evaluate shared protection under four mutually exclusive scenarios: normal operation and three single-link failures, each disabling both directions of one physical link (\Cref{tab:setup}). A demand follows its primary service path unless that path contains the failed link; only then does it use its predetermined backup and the backup's computing node. The simulation accounts for these path assignments; actual path switching is tested in the network emulation.

\paragraph{Original capacities}
\Cref{fig:m2-value}(a) compares Strict-RiskGuard with Scenario-Greedy at the original capacities. Strict-RiskGuard achieves higher accepted value in every tested demand set, with mean paired gains of $2.59\%$, $5.41\%$, and $5.29\%$ at $\lambda=16,32,48$. It also lowers rejection rates; at $\lambda=48$, the rate falls from $50.957\%$ to $48.392\%$. Both algorithms use the same shared-reservation and admission rules, so the observed gain reflects the benefit of price-based configuration selection.

\paragraph{Matched capacities}
\Cref{fig:m2-value}(b) compares RiskGuard with Greedy($\Cmatch$). RiskGuard increases accepted value by $3.58\%$, $10.33\%$, and $8.87\%$ at the three loads. At $\lambda=48$, RiskGuard achieves higher accepted value despite a higher rejection rate ($38.773\%$ versus $31.667\%$). This pattern is consistent with RiskGuard's selective admission rule, which evaluates protection costs across all scenarios.

\begin{figure}[!htbp]
  \centering
  \includegraphics[width=\columnwidth]{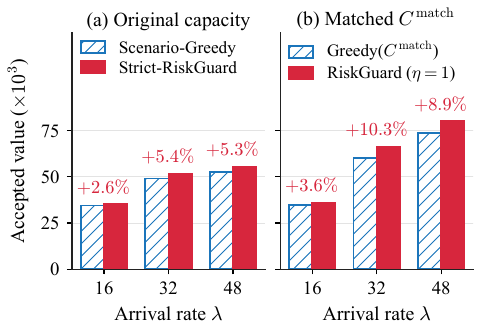}
  \caption{M2 accepted value: (a) original capacities; (b) matched capacities.}
  \label{fig:m2-value}
\end{figure}

\Cref{fig:m2-cap} shows the additional capacity required by RiskGuard with $\eta=1$. At $\lambda=48$, total link and computing capacity increase by means of $16.31\%$ and $6.25\%$, respectively. For each demand set, we find the maximum ratio of load to original capacity across resources, time slots, and scenarios; these maxima average $2.171$. Thus, the aggregate capacity increase can coexist with substantially higher occupancy on individual resources.

\begin{figure}[!htbp]
  \centering
  \includegraphics[width=0.94\columnwidth]{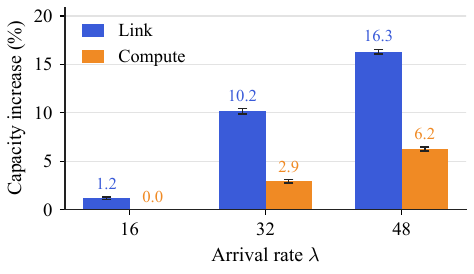}
  \caption{M2 capacity increase ($\eta=1$; mean and 95\% CI).}
  \label{fig:m2-cap}
\end{figure}

\Cref{tab:offline-m2} shows that RiskGuard is close to the matched-capacity offline optimum at light load. Although the ratio declines with load, RiskGuard still attains at least $84.20\%$ of that optimum at $\lambda=48$; Strict-RiskGuard attains at least $82.35\%$ of the original-capacity optimum. Both algorithms attain these value ratios without knowing future demands.

\begin{table}[H]
\vspace*{5mm}
\centering
\caption{M2 online/offline value ratio bounds over 15 demand sets.}
\label{tab:offline-m2}
\small
\renewcommand{\arraystretch}{1.12}
\setlength{\tabcolsep}{3pt}
\begin{tabular*}{\columnwidth}{@{\extracolsep{\fill}}llcr@{}}
\toprule
Algorithm & Capacity & $\lambda$ & $V/\OPT$ bracket \\
\midrule
Strict-RiskGuard & Original & 16 & 97.62--97.96\% \\
                 &          & 32 & 86.25--89.76\% \\
                 &          & 48 & 82.35--86.55\% \\
\midrule
RiskGuard        & $\Cmatch$ & 16 & 99.997--100.00\% \\
                 &           & 32 & 92.75--94.00\% \\
                 &           & 48 & 84.20--88.39\% \\
\bottomrule
\end{tabular*}
\par\smallskip
\begin{minipage}{\columnwidth}
\footnotesize
Notation and bounds follow \Cref{tab:offline-m1}.
\end{minipage}
\end{table}
\FloatBarrier

\paragraph{Shared-reservation savings}
\Cref{fig:m2-saving} compares cumulative shared and dedicated reservation for the same admitted demands and scenario routes. We obtain $S$ by summing the shared reservations defined in \Cref{sec:model} over resources and time slots. For $D$, each demand separately reserves the union of resources used by its scenario routes during its active slots, without sharing capacity with other demands. The mean saving $(D-S)/D$ across demand sets is $9.02\%$--$10.03\%$ for Strict-RiskGuard and $8.69\%$--$10.26\%$ for RiskGuard.

\begin{figure}[!htbp]
  \centering
  \includegraphics[width=0.94\columnwidth]{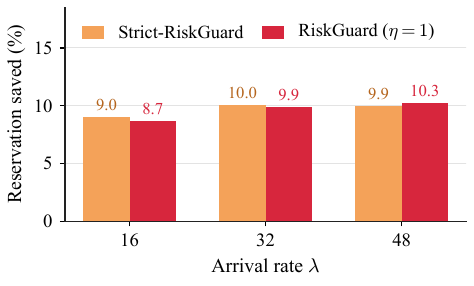}
  \caption{M2 shared-reservation savings for fixed demands and routes.}
  \label{fig:m2-saving}
\end{figure}
\FloatBarrier

\paragraph{Sensitivity to $\eta$}
\label{sec:eval-eta}
We vary $\eta$ to examine how it balances accepted value and additional capacity, and whether RiskGuard retains its advantage over Greedy under matched capacities. \Cref{fig:m2-eta} reports results for $\eta\in\{0.25,0.5,1,2,4\}$, with the matched capacity budget and Greedy baseline reconstructed for each setting. \Cref{fig:m2-eta}(a) shows accepted value against additional link capacity, while panel (b) reports gains over the corresponding matched-capacity baselines. In these experiments, smaller $\eta$ generally yields higher accepted value together with larger capacity requirements. At $\lambda=48$, the link-capacity increase is $49.16\%$ for $\eta=0.25$ and $16.31\%$ for $\eta=1$. For $\eta\ge2$, RiskGuard falls behind its matched-capacity Greedy baseline at $\lambda=32$ and $48$; $\eta=4$ falls behind at all three loads.
\begin{figure}[!htbp]
  \centering
  \includegraphics[width=\columnwidth]{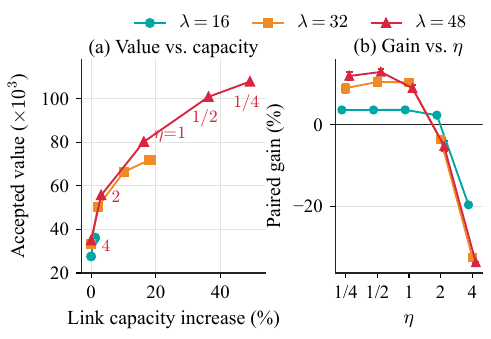}
  \caption{M2 sensitivity to $\eta$: (a) value--capacity trade-off;
  (b) paired value gain (95\% CI).}
  \label{fig:m2-eta}
\end{figure}

\FloatBarrier

\subsection{Network Emulation}
\label{sec:eval-emu}

We use network emulation to verify the execution of M1's dual-path forwarding and M2's switching to precomputed backup routes, and to measure packet delivery during these operations.

\paragraph{Setup}
We build a container-based network emulation testbed with 22 containerized nodes connected by 36 virtual Ethernet (veth) pairs on an Alibaba Cloud ECS host. Linux \texttt{tc} configures the link conditions, and UDP traffic is used to replay the simulation decisions. One simulation rate unit corresponds to $0.1$\,Mbps, and one slot to $0.5$\,s. Links have a 5\,ms one-way delay and a 100-packet queue; UDP packets are 1000\,B in M1 and 1200\,B in M2.

For each load, we replay two demand sets three times each. Capacity checks use the original capacities for Strict-RiskGuard and Scenario-Greedy, and the matched capacities for the other replayed algorithms. The controller tracks computing-resource reservations without executing actual computing workloads. Delivery rate is the fraction of transmitted packets received, allowing a 2\,s drain period after transmission ends.

\paragraph{M1: protected routes}
TD and Greedy($\Cmatch$) transmit each logical packet simultaneously over the primary and backup paths under normal operation. Protected delivery counts a logical packet if either copy arrives, whereas per-path delivery counts each copy separately. \Cref{tab:e2} shows near-complete protected delivery for both algorithms, with primary--backup duplication compensating for some losses on individual paths. The replays also pass checks of route execution, computing-node traversal, resource reservation and release, and controller capacity budgets.

\begin{table}[!htbp]
\vspace*{5mm}
\centering
\caption{Mean M1 delivery rates (two demand sets, each replayed three times, per load and algorithm).}
\label{tab:e2}
\footnotesize
\setlength{\tabcolsep}{3pt}
\begin{tabular}{@{}crrrr@{}}
\toprule
& \multicolumn{2}{c}{Protected} & \multicolumn{2}{c}{Per-path copies} \\
\cmidrule(lr){2-3}\cmidrule(l){4-5}
$\lambda$ & TD & Greedy($\Cmatch$) & TD & Greedy($\Cmatch$) \\
\midrule
10 & 100.000\% & 100.000\% & 100.000\% & 99.994\% \\
16 & 100.000\% & 100.000\% & 100.000\% & 99.747\% \\
24 & 100.000\% & 99.972\% & 100.000\% & 99.253\% \\
\bottomrule
\end{tabular}
\end{table}

\paragraph{M2: scenario execution and link cut}
We first replay precomputed routes for normal operation and the three failure scenarios, with the designated link already disabled in each failure scenario. All 288 runs pass checks of route execution, computing-node traversal, and resource reservation and release. We then conduct 96 dynamic replays at $\lambda=48$, including normal-operation controls. In failure replays, the designated physical link is cut at 37.5\,s. The controller notifies senders whose primary paths traverse the failed link to switch to their precomputed backup paths.

\Cref{fig:e1} shows a brief dip in delivery around switching. In \Cref{tab:e3}, the mean overall delivery rate for the first 2\,s window after the cut is at least $99.97\%$ for every algorithm. Affected demands experience a larger drop, while delivery in the subsequent stable window is nearly complete for all algorithms. These results show that precomputed backup routes can be activated in a real network stack with limited impact on overall delivery under the tested conditions.

\begin{figure}[!htbp]
  \centering
  \includegraphics[width=\columnwidth]{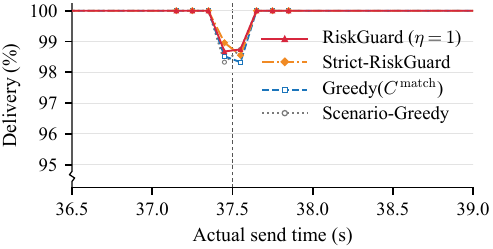}
  \caption{M2 delivery during link failure ($\lambda=48$, demand set 1103, $f_1$). Each 100-ms send-time bin pools packet counts across three repetitions. Vertical axis starts at 95\%.}
  \label{fig:e1}
\end{figure}

\begin{table}[!htbp]
\centering
\caption{M2 delivery after a link cut: mean per-run delivery rates over 18 failure runs per algorithm.}
\label{tab:e3}
\footnotesize
\setlength{\tabcolsep}{3pt}
\begin{tabular}{@{}lrrr@{}}
\toprule
Algorithm & First 2\,s, all & First 2\,s, affected & From $+5$\,s \\
\midrule
Scenario-Greedy & 99.9748\% & 99.5328\% & 99.9991\% \\
Strict-RiskGuard & 99.9756\% & 99.5662\% & 100.0000\% \\
RiskGuard ($\eta=1$) & 99.9700\% & 99.4495\% & 100.0000\% \\
Greedy($\Cmatch$) & 99.9795\% & 99.6257\% & 100.0000\% \\
\bottomrule
\end{tabular}
\par\smallskip
\begin{minipage}{\columnwidth}
\footnotesize
Windows use actual packet send times relative to the cut. Affected demands have primary paths traversing the failed link. The last column covers all demands from 5\,s after the cut until sending ends.
\end{minipage}
\end{table}
\par
\FloatBarrier
\endgroup

\par\vspace*{-12mm}
\section{Conclusion}
\label{sec:conc}

We developed online admission and configuration-selection algorithms that jointly price communication and computing resources for dedicated and scenario-shared protection. The analysis characterizes the trade-off between accepted value and capacity augmentation, while strict variants accommodate deployments with fixed capacity budgets. On the tested demand sets, TD and RiskGuard with $\eta=1$ retain a value advantage over greedy baselines under matched capacity budgets. With admitted demands and scenario routes held fixed, shared protection also reduces total reservation. These findings show how resource-aware admission and configuration selection can complement backup sharing. Network emulation further verifies the execution of the selected routes and notification-triggered switching to precomputed backups.

The current evaluation covers the tested topology and candidate-generation setting. Future work will examine larger candidate sets and additional topologies, and incorporate actual computing services and automatic failure detection to further assess deployment performance.

\FloatBarrier
\bibliographystyle{IEEEtran}
\par\vspace*{-3mm}
\bibliography{references}

\end{document}